\documentclass[aps,prc,twocolumn,superscriptaddress,floatfix,nofootinbib,longbibliography]{revtex4-2}

\usepackage[utf8]{inputenc}
\usepackage[T1]{fontenc}
\usepackage{lmodern}
\usepackage{amsmath,amssymb,bm,mathtools,mathrsfs}

\usepackage{graphicx}
\usepackage{color}
\usepackage{multirow}
\usepackage{xcolor}
\usepackage[colorlinks=true,citecolor=blue!55!black,linkcolor=blue!55!black,urlcolor=blue!55!black]{hyperref}
\usepackage{booktabs}
\usepackage{microtype}

\usepackage{orcidlink}
\makeatletter
\def\NAT@def@citea{\def\@citea{\NAT@separator}}
\makeatother

\newcommand{\aTV}{\alpha_{TV}}
\newcommand{\dTV}{\delta_{TV}}
\newcommand{\Stn}{S_{2n}}
\newcommand{\Mg}[1]{$^{#1}$Mg}

\begin{document}

\title{Reduced-basis emulator for the deformed relativistic Hartree-Bogoliubov theory in continuum:
Uncertainties at the magnesium drip line}

\author{Xiang-Xiang Sun\orcidlink{0000-0003-2809-4638}}
\email{sunxiangxiang@itp.ac.cn}
\affiliation{Institute of Theoretical Physics, Chinese Academy of Sciences, Beijing 100190, China}

\date{\today}

\begin{abstract}
A reduced-basis emulator is constructed for the deformed relativistic Hartree-Bogoliubov theory in continuum (DRHBc).
The relativistic Hartree-Bogoliubov equation is projected on a basis obtained from a few tens of full solutions.
For the neutron-rich nuclei \Mg{36\text{--}46}, the emulators reproduce the binding energies of the full solver to a few keV.
With a quasi-Newton iteration they are $70$ to $100$ times faster for \Mg{36,38,40}, and for \Mg{42,44,46} the speed-up is about $25$.
By propagating a distribution of the couplings, we find that
the separation energies and the neutron skin of \Mg{40} are mainly controlled by the isovector coupling.
The two-neutron separation energies $\Stn$ from \Mg{38} to \Mg{46} show strong linear correlations.
One separation energy therefore largely determines the position of the drip line.
The isovector strength is then constrained by the AME2020 separation energies of \Mg{38} and \Mg{40}, which are extrapolations rather than measurements.
With this strength, \Mg{40} is weakly bound and develops a $p$-wave halo component, but $^{208}$Pb is underbound by about $22$~MeV.
A rescaling of this coupling alone cannot describe the drip line and heavy nuclei at the same time.
\end{abstract}

\maketitle

\section{Introduction}

Predictions of nuclear density functional theory far from stability rely on the interactions usually 
adjusted near the valley of $\beta$ stability~\cite{Niksic2008,Kortelainen2010,Zhao2010}.
The isovector channel, which governs the move to large neutron excess, 
is the part of a functional least constrained by nuclei near stability~\cite{Reinhard2010,RocaMaza2018}.
The difficulty of describing the parity-violating asymmetries of $^{208}$Pb and $^{48}$Ca
at the same time indicates that this channel is still not well determined~\cite{Adhikari2021,Adhikari2022,Reinhard2022}.
At the magnesium drip line the uncertainty is of the same size as the effect to be predicted.
PC-PK1, one of the most successful density functionals for the global description of nuclear masses~\cite{Zhang2020,Zhang2022}, 
gives a two-neutron separation energy of $2.6$~MeV for \Mg{40}, 
whereas the AME2020 evaluation suggests $0.7(7)$~MeV~\cite{Huang2021,Wang2021}.
Whether \Mg{40} develops a halo, and whether \Mg{42} is bound, is decided within a fraction of an MeV,
and this decides where the neutron drip line lies~\cite{Dobaczewski2014,Erler2012,Neufcourt2020}.
A statistical estimate needs thousands of self-consistent solutions.
One deformed calculation with continuum coupling takes about one minute for a light nucleus, 
so a direct propagation through the theory used for these nuclei has not been feasible.

\Mg{40} is the heaviest magnesium isotope observed, and it is not known whether \Mg{42} is bound~\cite{Baumann2007,Ahn2022}.
The masses of \Mg{38} and \Mg{40} have not been measured.
The AME2020 values are estimates from systematics~\cite{Huang2021,Wang2021}.
Shell-model calculations place the drip line at \Mg{42}~\cite{Tsunoda2020}.
Skyrme Hartree-Fock-Bogoliubov calculations selected by the existence of $^{39}$Na find \Mg{42} weakly bound~\cite{Chai2020}.
A semirealistic interaction binds no magnesium isotope beyond $N=28$~\cite{Nakada2018}.
With covariant density functionals in the continuum, the last bound isotope is \Mg{42} or \Mg{46}, depending on the functional~\cite{Li2012,Sun2021SciBull}.
\Mg{40} is a halo nucleus in Ref.~\cite{Nakada2018}.
In the deformed relativistic Hartree-Bogoliubov theory in continuum its valence neutrons are dominated by $f$-wave components~\cite{Sun2021AMP}.

A description of these nuclei has to treat pairing, deformation, and the continuum together~\cite{Dobaczewski1996,Meng1996,Meng1998,Meng2006,Vretenar2005,Meng2016book}.
In a deformed weakly bound system the components of low orbital angular momentum dominate the density at large distances, and the halo may have a shape different from that of the core~\cite{Misu1997,Hamamoto2004,Zhou2010}.
The deformed relativistic Hartree-Bogoliubov theory in continuum (DRHBc)~\cite{Zhou2010,Li2012,Li2012odd} does this by solving the relativistic Hartree-Bogoliubov (RHB) equation in a Dirac Woods-Saxon basis~\cite{Zhou2003}.
It predicted the shape decoupling of the core and the halo in \Mg{42} and \Mg{44}~\cite{Zhou2010,Li2012}.
It has been applied to the carbon isotopes~\cite{Sun2018,Sun2020}, to the halo of \Mg{37}~\cite{Zhang2023Mg37}, and to deformed halos with $40<A<90$~\cite{Lu2026PRC}.
Angular momentum projection~\cite{Sun2021SciBull,Sun2021AMP} and particle-number restoration with configuration mixing~\cite{Sun2026C22} have been added while keeping the continuum.
With the point-coupling functional PC-PK1~\cite{Zhao2010}, the same theory gives a mass table from even-even nuclei~\cite{Zhang2020,Zhang2022} through odd-$A$ and even-$Z$ nuclei~\cite{Zhang2022odd,Guo2024mt2} to $8\le Z\le120$~\cite{DRHBc2026}.
A triaxial version in the continuum has been developed and applied to neutron-rich aluminum isotopes~\cite{Zhang2023TRHBc,Zhang2025TRHBc}.
Density-dependent couplings~\cite{Chen2012dd}, giant resonances~\cite{Sun2022FAM}, superheavy nuclei beyond the drip line~\cite{Zhang2021SH}, and charge radii~\cite{Pan2025radii} have also been studied.
Further applications are reviewed in Refs.~\cite{Meng2015_JPG42-093101,Sun2024_NPR41-75,Zhang:2025cxi} and references therein.

The uncertainty is obtained by propagating a distribution of the couplings through the calculation~\cite{Dobaczewski2014,Schunck2015}.
For a Skyrme functional this has been done with a Gaussian-process emulator, and the samples were propagated to masses, the two-neutron drip line, and fission barriers~\cite{McDonnell2015}.
Bayesian model averaging of existing mass models gives probabilities of existence without varying the parameters of each model~\cite{Neufcourt2019,Neufcourt2020}.
For the DRHBc theory the corresponding propagation has been out of reach.
Emulators based on eigenvector continuation and reduced-basis methods remove this obstacle by projecting the equations on a few exact solutions, and they return the complete solution rather than one observable at a time~\cite{Frame2018,Konig2020,Quarteroni2016,Hesthaven2016,Melendez2022,Drischler2023,Duguet2024}.
Such emulators exist for spherical nuclei without pairing~\cite{Bonilla2022,Giuliani2023,Anderson2024}, for multireference covariant density functional theory~\cite{Zhang2025SP}, and, with empirical interpolation, for axially deformed Skyrme calculations~\cite{Lay2026,Barrault2004,Chaturantabut2010}.
None of them covers superfluid deformed nuclei coupled to the continuum, where the density falls by many orders of magnitude and the Fermi energy can approach zero.

In this work we construct that emulator for the DRHBc theory with point-coupling functionals.
Deformation, pairing, and the continuum are included.
Because the densities are linear in the reduced density matrix and the nonlinear part of the functional is local on a radial mesh, only orthogonal projections are required.
We apply the emulator to the even isotopes from \Mg{36} to \Mg{46}, propagate a wide prior on the isovector channel of PC-PK1, and identify the couplings that control the neutron-side observables.
The separation energies of AME2020 then select a narrow range of the isovector coupling.
We examine what this implies for the halo of \Mg{40}, for the drip line, and for nuclear matter and heavy nuclei.

This paper is organized as follows.
Section~\ref{sec:theory} summarizes the DRHBc theory and describes the emulator.
Numerical details are given in Sec.~\ref{sec:num}.
Section~\ref{sec:results} presents the performance of the emulator and the results for the Mg isotopes.
A summary is given in Sec.~\ref{sec:summary}.

\section{Theoretical framework}\label{sec:theory}

\subsection{The DRHBc theory with a point-coupling functional}

In the point-coupling version of covariant density functional theory~\cite{Burvenich2002,Zhao2010} 
the nucleons interact through contact terms. With PC-PK1 the scalar and vector potentials of the Dirac Hamiltonian $h_D=\bm\alpha\cdot\bm p+V(\bm r)+\beta[M+S(\bm r)]$ are
\begin{align}
S &= \alpha_S\rho_S+\beta_S\rho_S^2+\gamma_S\rho_S^3+\delta_S\Delta\rho_S,\label{eq:S}\\
V &= \alpha_V\rho_V+\gamma_V\rho_V^3+\delta_V\Delta\rho_V+eA^0\frac{1-\tau_3}{2}\nonumber\\
  &\quad+\tau_3\left(\aTV\rho_{TV}+\dTV\Delta\rho_{TV}\right),\label{eq:V}
\end{align}
where $\rho_S$, $\rho_V$ and $\rho_{TV}$ are the isoscalar-scalar, 
isoscalar-vector and isovector-vector densities and $A^0$ is the Coulomb field. 
The functional has nine coupling constants, $\bm c=(\alpha_S,\beta_S,\gamma_S,\delta_S,\alpha_V,\gamma_V,\delta_V,\aTV,\dTV)$.

Pairing correlations and the mean field are treated together by the RHB equation
\begin{equation}
\begin{pmatrix} h_D-\lambda_\tau & \Delta\\ -\Delta^* & -h_D^*+\lambda_\tau\end{pmatrix}
\begin{pmatrix} U_k\\ V_k\end{pmatrix}=E_k\begin{pmatrix} U_k\\ V_k\end{pmatrix},\label{eq:rhb}
\end{equation}
with the Fermi energy $\lambda_\tau$ of neutrons or protons, 
the quasiparticle energy $E_k$, and the pairing field $\Delta$ generated by a density-dependent zero-range force,
\begin{equation}
V^{pp}(\bm r_1,\bm r_2)=\frac{V_0}{2}(1-P^\sigma)\delta(\bm r_1-\bm r_2)\left(1-\frac{\rho(\bm r_1)}{\rho_{\rm sat}}\right).\label{eq:vpp}
\end{equation}
For axially deformed nuclei with spatial reflection symmetry, 
potentials and densities are expanded using Legendre polynomials,
\begin{equation}
f(\bm r)=\sum_{\lambda=0,2,4,\dots}f_\lambda(r)P_\lambda(\cos\theta),\label{eq:legendre}
\end{equation}
and the quasiparticle wave functions are expanded in the eigenstates of a spherical Dirac Hamiltonian 
with Woods-Saxon potentials, including states in the Dirac sea~\cite{Zhou2003,Li2012}. 
The RHB matrix decomposes into blocks of good parity $\pi$ and projection $\Omega$ of the angular momentum on the symmetry axis.
From the solutions one obtains the density matrix $\rho=V^*V^T$ and the pairing tensor $\kappa=V^*U^T$ of each block, 
the densities, the new potentials through Eqs.~\eqref{eq:S} and \eqref{eq:V}, and the equations are iterated to self-consistency.

\subsection{Reduced-basis emulator}

We consider the family of functionals with couplings 
$c_i=\theta_i c_i^{(0)}$, where $c_i^{(0)}$ are the PC-PK1 values and $\bm\theta$ is a vector of nine scale factors. 
The emulator consists of an offline stage, performed once for each nucleus, and an online stage that returns the solution for a new $\bm\theta$.

\subsubsection{Galerkin projection}

In an $\Omega^{\pi}$ block of dimension $D$, let $\Phi$ be a $D\times d$ matrix with orthonormal columns and $d\ll D$.
Restricting the single-particle space of the block to the span of $\Phi$ turns Eq.~\eqref{eq:rhb} into a $2d\times2d$ problem, with the matrices
\begin{equation}
h_{\rm red}=\Phi^Th_D\Phi,\qquad\Delta_{\rm red}=\Phi^T\Delta\Phi,\label{eq:galerkin}
\end{equation}
whose solutions give the reduced density matrix $\rho_{\rm red}$ and pairing tensor $\kappa_{\rm red}$.
This is a Galerkin projection of the RHB equation.
It keeps the variational character of the equation and the symmetries of the block structure.

The basis $\Phi$ is obtained from a proper orthogonal decomposition (POD) of snapshots. Full solutions are computed at $n_s$ training points $\bm\theta_j$. For each block the lower components $V_k$ of all quasiparticle states that contribute to the densities, taken from all training solutions, form the columns of a matrix $X$; its singular value decomposition $X=W\Sigma Y^T$ provides orthonormal vectors ordered by their singular values $\sigma_k$, and we keep those with
\begin{equation}
\sigma_k/\sqrt{n_s}>\varepsilon.\label{eq:tol}
\end{equation}
Since $\sum_k\sigma_k^2/n_s$ is the mean occupation of the block per training solution, $\varepsilon$ bounds the root-mean-square amplitude of the neglected components. The rows of $X$ that belong to positive-energy states and to Dirac-sea states of the Woods-Saxon basis are decomposed separately, so that $\Phi$ is block diagonal in these two sectors.

\subsubsection{Field and density modes}

With the projection~\eqref{eq:galerkin} alone, every iteration would still build $h_D$ and $\Delta$ in the full basis and sum the densities over $D^2$ pairs of basis states. Both steps are removed by two further orthogonal decompositions that exploit the structure of the problem.

First, $h_D$ and $\Delta$ are linear in the local fields. The basis diagonalizes a spherical Dirac Hamiltonian $h_{\rm WS}$ with Woods-Saxon potentials, and we write $h_D=h_{\rm WS}+\delta h$, where $\delta h$ is linear in the multipole components of $V+S$ and $V-S$ measured from the Woods-Saxon potentials. These components and those of the pairing field of one isospin are collected in a vector $\bm F$. A POD of these vectors, taken from the converged training solutions and, with a smaller weight, from the iterations leading to them, gives orthonormal field modes $\bm\varphi_m$, and
\begin{equation}
h_{\rm red}=\Phi^Th_{\rm WS}\Phi+\sum_{m}a_m H^{(m)},\qquad a_m=\bm\varphi_m\cdot\bm F,\label{eq:fieldmodes}
\end{equation}
where $\Phi^Th_{\rm WS}\Phi$ involves only the energies of the basis states and the matrices $H^{(m)}=\Phi^T\delta h[\bm\varphi_m]\Phi$ are computed once offline; $\Delta_{\rm red}$ is treated in the same way. The fields of the iterations are included so that the expansion is accurate also for the unconverged fields that occur during the iteration at a new parameter point.

Second, the densities are linear in $\rho_{\rm red}$ and $\kappa_{\rm red}$. The vector $\bm R$ of all multipole components of $\rho_S$, $\rho_V$ and of the pairing densities is expanded in orthonormal density modes $\bm\psi_m$ from a POD of the training densities,
\begin{equation}
\bm R\simeq\sum_m b_m\bm\psi_m,\quad b_m=\sum_{\rm blocks}{\rm Tr}\left[G^{(m)}_\rho\rho_{\rm red}+G^{(m)}_\kappa\kappa_{\rm red}\right],\label{eq:densmodes}
\end{equation}
where $G^{(m)}_\rho$ and $G^{(m)}_\kappa$ are $d\times d$ matrices computed offline. Because the map from $(\rho_{\rm red},\kappa_{\rm red})$ to $\bm R$ is linear, the orthogonal projection~\eqref{eq:densmodes} is exact up to the truncation of the modes.

The only nonlinear step is the step from the densities to the potentials, and it is local.
Equations~\eqref{eq:S} and \eqref{eq:V} are evaluated on the radial mesh for a few multipoles, exactly as in the full solver, and the scale factors $\bm\theta$ enter here.
Hyper-reduction methods, such as the empirical interpolation method~\cite{Barrault2004,Chaturantabut2010}, are therefore not needed.
This relies on the locality of the functional and of the pairing force, and on the use of a spherical radial basis.
It would not hold for exchange terms or for finite-range pairing forces.

After convergence the densities are evaluated once more from the reduced solution without truncation of the density modes, and energies, radii and deformations are calculated from them. The center-of-mass correction is evaluated at the same stage. The canonical states of the reduced solution are the eigenvectors of the $d\times d$ density matrix $\rho_{\rm red}$ of each block, mapped to the full basis by $\Phi$; they are inserted in the expression for $\langle\hat{\bm P}^2\rangle$, including its exchange terms~\cite{Bender2000}, with the matrix elements of the momentum operator between the basis states computed once for each nucleus.

\subsubsection{Online iteration}

The self-consistent problem is iterated as in the full solver. The iterated quantity is the vector $\bm x$ of the local fields and pairing densities on the radial mesh, and one iteration consists of the projection of the fields on the field modes, the solution of the reduced RHB problems with the Fermi energies adjusted to the particle numbers, the evaluation of the densities through the density modes, and the local step of Eqs.~\eqref{eq:S} and \eqref{eq:V}. Its cost does not depend on the dimension of the full basis.

The fixed point is obtained either with the modified Broyden mixing used in the full solver~\cite{Baran2008} or with a quasi-Newton iteration.
For the latter, a POD of the iterates of reduced runs at the training points gives a basis $\Psi$ of about $250$ vectors for $\bm x$.
The Jacobian of the residual in the span of $\Psi$ is computed by finite differences at every training solution.
Each iteration takes a Newton step in the span of $\Psi$ and a damped fixed-point step in its orthogonal complement.
A new parameter point starts from the Jacobian of the nearest training point, which is then improved by Broyden updates.
The quasi-Newton iteration is constructed so that it changes the path to the fixed point but not the fixed point itself.
If it does not converge, or if the pairing of a paired species collapses, the run is repeated with Broyden mixing.
Every run starts from a linear prediction of the solution built from the training solutions.

\subsection{Parameter distribution and constraint}\label{sec:prior}

The scale factors are distributed as a correlated Gaussian around $\bm\theta=\bm 1$, constructed in a Laplace approximation.
The isoscalar couplings are constrained by the properties of symmetric nuclear matter at saturation.
The adopted widths are $0.002$~fm$^{-3}$ for the saturation density, $0.1$~MeV for the energy per nucleon, $10$~MeV for the incompressibility, and $0.01$ for the Dirac effective mass $M^*/M$.
The binding energies and charge radii of $^{16}$O and $^{40}$Ca are also included, with widths $1$~MeV and $0.02$~fm.
Independent priors of width $0.05$ are assigned to the seven isoscalar scale factors, and of width $0.20$ to those of $\aTV$ and $\dTV$.
No constraint is imposed on the symmetry energy, so that the isovector channel is determined only by the Mg isotopes.
The resulting widths are $0.011$ to $0.050$ for the isoscalar scale factors and $0.20$ for the isovector ones.
The combination of $\alpha_S$ and $\alpha_V$ fixed by saturation is determined to $10^{-4}$.
This distribution is used to explore the sensitivity to the isovector channel over a range wider than a calibration to the original fit data would allow.
The consequences of this choice are examined in Sec.~\ref{sec:nm}.

Information from the mass evaluation is included by importance weights. With the two-neutron separation energies $\Stn(A)=E_B(A)-E_B(A-2)$ computed sample by sample,
\begin{equation}
w=\exp\left[-\sum_{A=38,40}\frac{\left(\Stn(A)-\Stn^{\rm ref}(A)\right)^2}{2\sigma_A^2}\right],\label{eq:weight}
\end{equation}
with the reference values $\Stn^{\rm ref}(A)$ and their uncertainties $\sigma_A$ given in Sec.~\ref{sec:num}.

\section{Numerical details}\label{sec:num}

We use the numerical conditions of the mass table~\cite{Zhang2020,DRHBc2026} for the DRHBc calculations in this work: 
a box of $R=20$~fm with a mesh size of $0.1$~fm, 
an energy cutoff $E_{\rm cut}=300$~MeV for the Dirac Woods-Saxon basis \cite{Zhou2003}
with the same number of states in the Dirac sea, an angular momentum cutoff $J_{\max}=23/2$, 
and $\lambda\le6$ in Eq.~\eqref{eq:legendre}. 
The full solver was checked against the published mass table.
The pairing strength is $V_0=-325$~MeV~fm$^3$ with $\rho_{\rm sat}=0.152$~fm$^{-3}$ 
and a smooth cutoff of the pairing space at a quasiparticle energy of $100$~MeV. 
In the emulator, the pairing space is defined by a window on the single-particle energies $e_i$ of the basis.
We will show later that this treatment considerably speeds up the emulator.
The pairing field and the pairing tensor are multiplied on both sides by $\sqrt{f_i}$, with $f_i=\{1+\exp[(e_i-E_w)/\Gamma]\}^{-1}$, $E_w=10$~MeV, and $\Gamma=1$~MeV.
This corresponds to projecting the pairing force~\eqref{eq:vpp} on the basis states below $E_w$.
The weights do not depend on the solution and are absorbed into the reduced operators.
The strength is refitted to $V_0=-556.8$~MeV~fm$^3$, so that the average neutron pairing gap of \Mg{38}, $2|E_{\rm pair}|/|{\rm Tr}\,\kappa|$, equals that of the standard mass-table calculation.
The dependence on $E_w$ is examined in Sec.~\ref{sec:window}.
The emulators, and the full solutions used to train and test them, use this window.
Unless stated otherwise, the full-solver results in Secs.~\ref{sec:structure}, \ref{sec:window}, and \ref{sec:nm} use the standard pairing cutoff.
The difference between the two treatments of the pairing space is quantified in Sec.~\ref{sec:window}.

Each emulator is trained on $40$ full solutions.
The training points are taken from a Latin hypercube in the whitened parameters, 
within two standard deviations, which for the isovector couplings corresponds to $0.6\le\theta_{\aTV},\theta_{\dTV}\le1.4$.
Solutions that do not converge within $150$ iterations are discarded.
The tolerances are $\varepsilon=10^{-4}$ for the reduced basis, 
$10^{-6}$ for the field modes, and $10^{-9}$ for the density modes, 
relative to the largest singular value in the latter two cases.
The uncertainty propagation uses $1000$ samples of the distribution in Sec.~\ref{sec:prior}, 
and each whitened variable is limited to two standard deviations.
The training points were generated with a preliminary covariance matrix.
It differs from the final one by $1.5\%$ in the width of $\delta_V$ and by less than $0.2\%$ in the other widths.
The samples lie inside the training domain, except for excursions of about $2\%$ of its half-width.
The timings given below refer to $14$ threads of an Apple M5 Pro processor.

For \Mg{36} and \Mg{40}, an iteration started from Woods-Saxon potentials converges to a solution without neutron pairing.
Starting instead from the paired solution of \Mg{38} leads to a paired solution that is lower in energy by $0.01$ to $0.3$~MeV, depending on the couplings.
These paired solutions agree with the mass-table values and are used throughout.
In AME2020, the mass of \Mg{36} is measured, with an uncertainty of $0.69$~MeV.
The masses of \Mg{38} and \Mg{40} are estimated from systematics \cite{Huang2021,Wang2021}, 
and $\Stn^{\rm ref}(^{38}{\rm Mg})=2.45\pm0.85$~MeV and $\Stn^{\rm ref}(^{40}{\rm Mg})=0.67\pm0.71$~MeV.
It should be stressed that these values are evaluated extrapolations, not measurements.
The extrapolated masses of \Mg{38} and \Mg{40} are, however, derived from the same systematics, 
and AME2020 gives no correlation between them.
We therefore treat the two reference values as independent in Eq.~\eqref{eq:weight}.
The effect of the anticorrelation is given in Sec.~\ref{sec:drip}.

\section{Results and discussion}\label{sec:results}

\subsection{Performance of the emulator}

\begin{figure}[tb]
\includegraphics[width=\columnwidth]{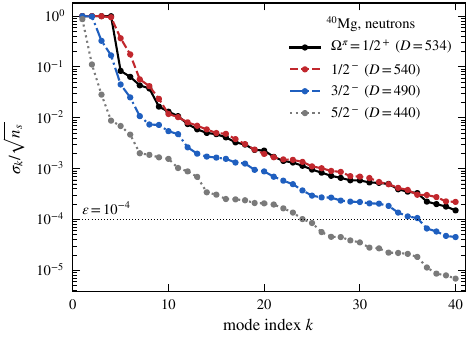}
\caption{The first $40$ singular values of the snapshot matrices of four neutron blocks of \Mg{40}, normalized by the square root of the number $n_s=36$ of training solutions. $D$ is the dimension of the block in the Dirac Woods-Saxon basis. The dotted line marks the tolerance $\varepsilon$ of Eq.~\eqref{eq:tol}.}\label{fig:pod}
\end{figure}

Figure~\ref{fig:pod} shows the singular values for the neutron blocks of \Mg{40} that contain the valence orbitals.
After the few values close to one, which correspond to the fully occupied levels, the singular values fall by two to three orders of magnitude within the first ten to twenty modes and then decrease slowly.
This tail reflects the pairing correlations and the variation of the weakly bound and continuum orbitals with the couplings.
With $\varepsilon=10^{-4}$, the several thousand basis states are reduced to a few hundred vectors.

\begin{table}[tb]
\caption{Emulators for \Mg{36,38,40}: number of converged training solutions, reduced dimensions for neutrons and protons, numbers of field and density modes, maximum deviations from the full solver over the test points for the total energy without the center-of-mass correction, the binding energy, the matter radius, the quadrupole deformation and the neutron pairing energy, and mean wall time per run with the number of iterations in parentheses. The deviations are those of the runs with Broyden mixing, from which the quasi-Newton runs differ by less than $3\%$; the speed-up refers to the quasi-Newton iteration.}\label{tab:emu}
\begin{ruledtabular}
\begin{tabular}{lccc}
 & \Mg{36} & \Mg{38} & \Mg{40}\\
\hline
Training solutions & 39 & 39 & 36\\
$d_n/d_p$ & 239/66 & 277/63 & 334/68\\
Field modes $n/p$ & 85/133 & 85/132 & 96/149\\
Density modes $n/p$ & 148/223 & 151/215 & 162/226\\
$\delta E_{\rm tot}$ (keV) & 0.48 & 0.54 & 1.65\\
$\delta E_B$ (keV) & 1.8 & 1.4 & 5.1\\
$\delta r_m$ ($10^{-4}$ fm) & 1.2 & 1.5 & 1.9\\
$\delta\beta$ ($10^{-4}$) & 2.5 & 2.4 & 1.9\\
$\delta E^n_{\rm pair}$ (keV) & 7.9 & 2.0 & 21\\
Full solver (s) & 39.6 (27.0) & 36.3 (24.4) & 64.9 (48.0)\\
Broyden (s) & 1.56 (38.1) & 2.14 (60.9) & 1.93 (43.0)\\
Quasi-Newton (s) & 0.46 (8.7) & 0.53 (9.1) & 0.65 (8.6)\\
Speed-up & 87 & 69 & 100\\
\end{tabular}
\end{ruledtabular}
\end{table}

The accuracy and the cost of the three emulators are summarized in Table~\ref{tab:emu}.
The comparison is made at ten parameter points that were not used for training, and at nine points for \Mg{36}.
The binding energies are reproduced to a few keV, and the radii to $2\times10^{-4}$~fm.
The error of the binding energy is dominated by the center-of-mass correction.
Without this correction, the total energy, which is stationary, deviates by only about $1$~keV, whereas $\langle\hat{\bm P}^2\rangle$ responds linearly to errors of the solution.
The reduced dimension increases toward the drip line, and \Mg{40} is the most demanding case.
A looser tolerance, $\varepsilon=10^{-3}$, reduces the dimension by about a factor of two, but the errors in the binding energy then reach a few hundred keV.
This is not sufficient for separation energies.
Most of the speed-up comes from the iteration.
Broyden mixing needs several tens of iterations, while the quasi-Newton iteration needs about nine.

\begin{figure*}[tb]
\includegraphics[width=0.9\textwidth]{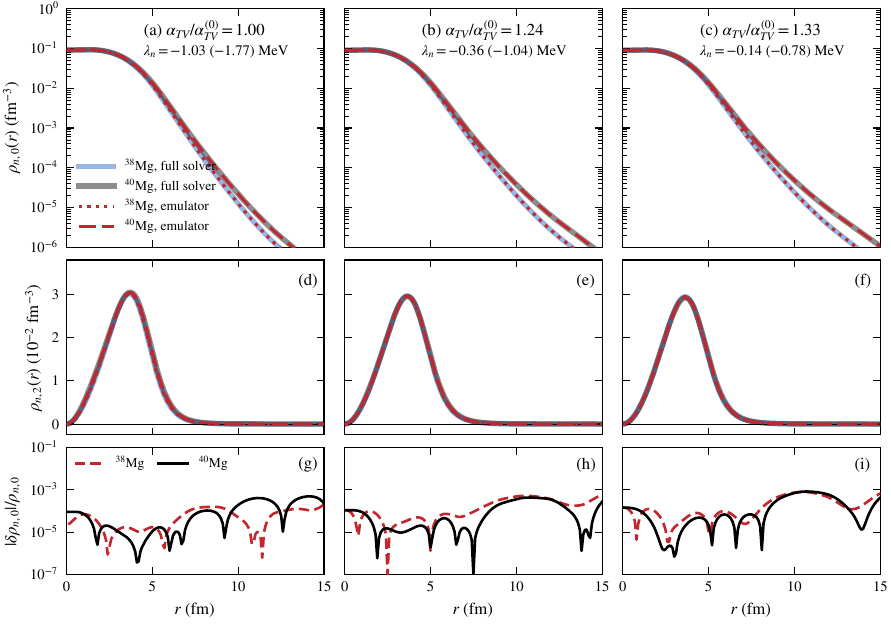}
\caption{Multipole components of the neutron densities of \Mg{40} and \Mg{38}, Eq.~\eqref{eq:legendre}, from the full solver (thick lines) and from the emulators (dashed and dotted lines), both with the pairing window $E_w=10$~MeV of Sec.~\ref{sec:num}, for PC-PK1 and for $\aTV$ scaled by $1.24$ and $1.33$ with the other couplings unchanged. The panels are labeled by the scale factor and by the neutron Fermi energy of \Mg{40} (of \Mg{38} in parentheses): (a)--(c) monopole component, (d)--(f) quadrupole component on a linear scale, and (g)--(i) relative deviation of the monopole component.}\label{fig:dens}
\end{figure*}

\begin{figure*}[tb]
\includegraphics[width=0.92\textwidth]{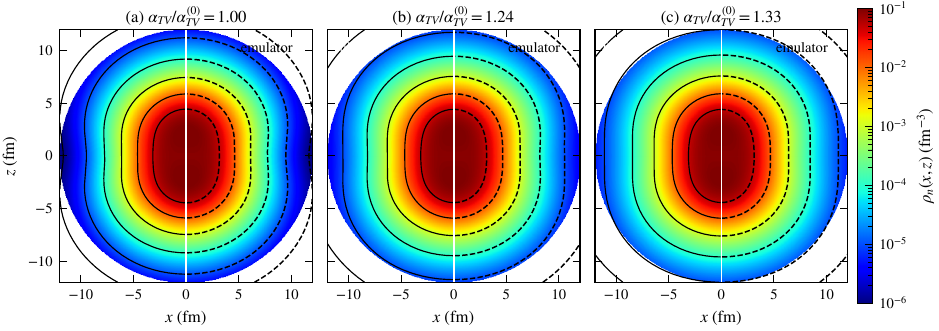}
\caption{Neutron density of \Mg{40} in the $x$-$z$ plane, with $z$ the symmetry axis, for the couplings of Fig.~\ref{fig:dens}. In each panel the left half is the full solution and the right half is the emulator, both with the pairing window $E_w=10$~MeV; the color scale is the same in all panels. Contour lines are drawn at $10^{-6}$, $10^{-5}$, $10^{-4}$, $10^{-3}$, $10^{-2}$, and $5\times10^{-2}$~fm$^{-3}$. Multipoles $\lambda\le4$ are included.}\label{fig:dens2d}
\end{figure*}

Integrated quantities can hide local errors, and such errors matter for halos.
Figures~\ref{fig:dens} and \ref{fig:dens2d} therefore compare the neutron density itself, for PC-PK1 and for $\aTV$ scaled by $1.24$ and $1.33$ with the other couplings unchanged.
These are the functionals whose structure is examined in Sec.~\ref{sec:structure}.
None of them is a training point.
As $\aTV$ increases, the tails of both nuclei grow, and the tail of \Mg{40} grows more strongly at large distances than that of \Mg{38}.
For both nuclei, the emulator follows the full solver over eight orders of magnitude.
The relative deviation of the monopole component stays at the level of $10^{-3}$ inside $15$~fm, and the quadrupole components agree to a similar accuracy.
In Fig.~\ref{fig:dens2d}, the contour lines of the two calculations join at the symmetry axis. 

\subsection{Sensitivity of \texorpdfstring{$^{40}$Mg}{40Mg} to the functional}

\begin{figure}[tb]
\includegraphics[width=\columnwidth]{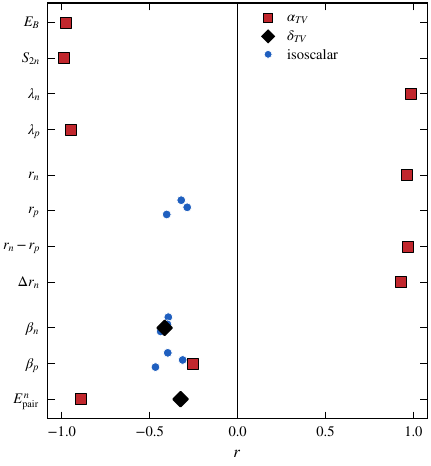}
\caption{Correlation coefficient $r$ between properties of \Mg{40} and the scale factors of the nine couplings of PC-PK1 for the prior distribution of Sec.~\ref{sec:prior}. Coefficients with $|r|<0.25$ are omitted. Squares mark $\aTV$, diamonds $\dTV$, and circles the seven isoscalar couplings; overlapping circles are offset vertically. $\Delta r_n=r_n(^{40}{\rm Mg})-r_n(^{38}{\rm Mg})$.}\label{fig:corr}
\end{figure}

\begin{figure*}[tb]
\includegraphics[width=0.9\textwidth]{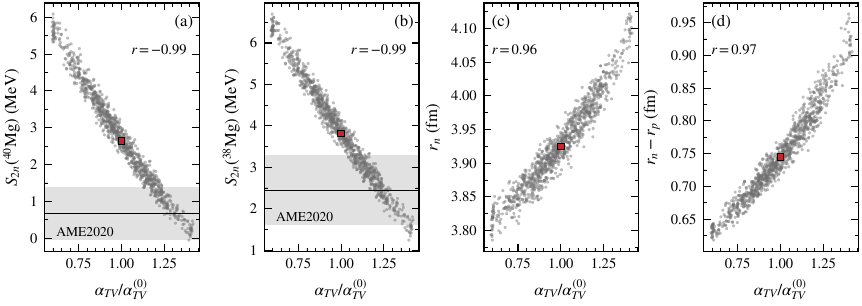}
\caption{Emulator results for the samples of the prior distribution against the scale factor of $\aTV$: (a), (b) two-neutron separation energies of \Mg{40} and \Mg{38}, (c) neutron radius, (d) neutron skin of \Mg{40}. Squares mark PC-PK1 and $r$ is the correlation coefficient. The bands in (a) and (b) show the AME2020 values, which are extrapolations of the mass surface.}\label{fig:atv}
\end{figure*}

Propagating the $1000$ samples through the emulators of \Mg{36}, \Mg{38}, and \Mg{40} takes about two hours with Broyden mixing, which is used for all the sampling runs.
The same calculations with the full solver would take about $39$ hours.
In $972$ samples all three calculations converged, and the remaining samples are discarded.
Figure~\ref{fig:corr} shows the correlation coefficients between the scale factors and the properties of \Mg{40}.
Most of the neutron-side quantities are governed by $\aTV$, with $|r|$ close to one.
The proton radius and the deformations respond instead to the isoscalar couplings, and the neutron deformation also responds to $\dTV$.
In the prior, $\alpha_S$ and $\alpha_V$ are almost fully correlated, so only their combination is meaningful.
The dependence on $\aTV$ is nearly linear, as shown in Fig.~\ref{fig:atv}.
Once this dependence is removed, the residual spread is small and comes mostly from $\dTV$.

\subsection{Constraint from the separation energies}

\begin{figure*}[tb]
\includegraphics[width=0.92\textwidth]{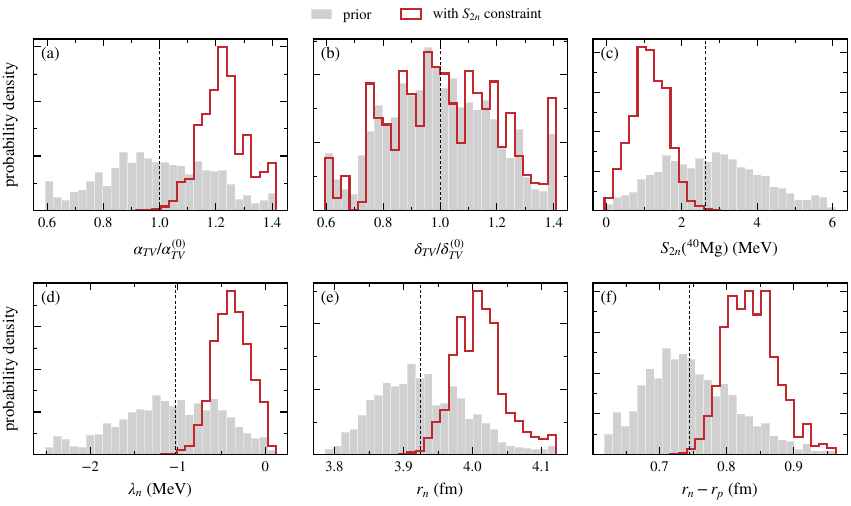}
\caption{Distributions of (a), (b) the scale factors of the isovector couplings and of (c) the two-neutron separation energy, (d) the neutron Fermi energy, (e) the neutron radius and (f) the neutron skin of \Mg{40}, for the prior (filled) and with the weights of Eq.~\eqref{eq:weight} (line). Dashed lines mark PC-PK1. The accumulation in the outermost bins of (a) and (b) results from limiting the samples to two standard deviations.}\label{fig:post}
\end{figure*}

\begin{table}[tb]
\caption{Mean values and standard deviations for the prior distribution and with the constraint of Eq.~\eqref{eq:weight}. Energies are in MeV and radii in fm. $\Delta r_n$ denotes $r_n(^{40}{\rm Mg})-r_n(^{38}{\rm Mg})$.}\label{tab:post}
\begin{ruledtabular}
\begin{tabular}{lcc}
 & Prior & Constrained\\
\hline
$\theta_{\aTV}$ & $0.99\pm0.19$ & $1.229\pm0.084$\\
$\theta_{\dTV}$ & $1.00\pm0.19$ & $1.02\pm0.19$\\
$\Stn(^{38}{\rm Mg})$ & $3.92\pm1.18$ & $2.46\pm0.45$\\
$\Stn(^{40}{\rm Mg})$ & $2.79\pm1.33$ & $1.15\pm0.48$\\
$\lambda_n(^{40}{\rm Mg})$ & $-1.10\pm0.59$ & $-0.38\pm0.21$\\
$r_n(^{40}{\rm Mg})$ & $3.928\pm0.065$ & $4.011\pm0.038$\\
$r_p(^{40}{\rm Mg})$ & $3.180\pm0.017$ & $3.174\pm0.016$\\
$r_n-r_p$ $(^{40}{\rm Mg})$ & $0.748\pm0.067$ & $0.837\pm0.039$\\
$r_n-r_p$ $(^{38}{\rm Mg})$ & $0.651\pm0.049$ & $0.715\pm0.024$\\
$\Delta r_n$ & $0.123\pm0.017$ & $0.146\pm0.013$\\
$\beta_n(^{40}{\rm Mg})$ & $0.449\pm0.008$ & $0.444\pm0.009$\\
$E^n_{\rm pair}(^{40}{\rm Mg})$ & $-4.35\pm1.07$ & $-5.53\pm0.46$\\
\end{tabular}
\end{ruledtabular}
\end{table}

PC-PK1 overestimates the two-neutron separation energies relative to AME2020.
In the standard calculation, $\Stn=3.86$ and $2.64$~MeV for \Mg{38} and \Mg{40}.
Weighting the samples with Eq.~\eqref{eq:weight} gives the distributions shown in Fig.~\ref{fig:post} and Table~\ref{tab:post}.
The constraint acts almost entirely on one coupling, $\theta_{\aTV}=1.229\pm0.084$.
$\dTV$ and the isoscalar couplings are not further constrained by the separation energies.
$\Stn(^{38}{\rm Mg})$ and $\Stn(^{40}{\rm Mg})$ are almost perfectly correlated, so no single value of $\aTV$ can reproduce both AME2020 central values.
The difference between the two calculated separation energies stays near $1.3$~MeV, whereas the evaluation differs by $1.78$~MeV.
The weighted distribution is therefore a compromise between the two evaluated values and the prior.
It gives $\Stn(^{38}{\rm Mg})=2.46\pm0.45$~MeV, close to the AME2020 value, and $\Stn(^{40}{\rm Mg})=1.15\pm0.48$~MeV, about $0.5$~MeV above the AME2020 central value but within its uncertainty.
\Mg{40} is then very weakly bound, with $\lambda_n=-0.38\pm0.21$~MeV, and both its neutron radius and its neutron skin are larger than for PC-PK1.

\begin{figure}[tb]
\includegraphics[width=\columnwidth]{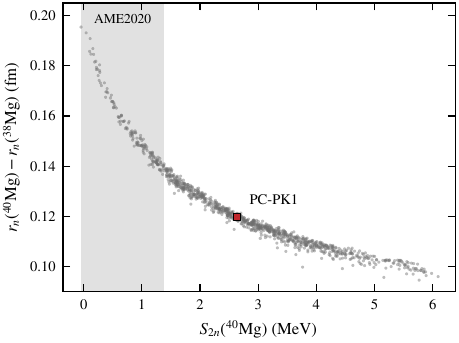}
\caption{Difference of the neutron radii of \Mg{40} and \Mg{38} against the two-neutron separation energy of \Mg{40} for the samples of the prior distribution. The square marks PC-PK1 and the band the AME2020 value.}\label{fig:jump}
\end{figure}

Figure~\ref{fig:jump} shows the increase of the neutron radius from \Mg{38} to \Mg{40}.
It is nearly a single smooth function of $\Stn(^{40}{\rm Mg})$, independent of the other couplings.
The increase becomes steeper below about $1.5$~MeV, as expected when weakly bound orbitals with low angular momentum become occupied.

\subsection{Structure of \texorpdfstring{$^{40}$Mg}{40Mg}}\label{sec:structure}

To examine the structure of \Mg{40} near the couplings selected in Table~\ref{tab:post}, we use the full solver with the standard pairing cutoff.
This calculation provides the canonical basis.
Table~\ref{tab:halo} lists global observables for three values of $\theta_{\aTV}$, with the other couplings kept at their PC-PK1 values.
Table~\ref{tab:conf} gives the corresponding $pf$-shell spectrum.
The canonical neutron spectrum has a gap of about $2$~MeV below the last two bound occupied levels, marked by the horizontal line in Table~\ref{tab:conf}.
We take the levels above this gap, including those in the continuum, as the valence space, and the remaining levels as the core.

\begin{table}[tb]
\caption{Full-solver results for \Mg{40} with the standard pairing cutoff for three scale factors of $\aTV$: separation and Fermi energies (MeV), neutron radius, number $N_v$ and rms radius $r_v$ of the neutrons in canonical levels above the gap, rms radius $r_c$ of the core, ratio of the quadrupole deformations of valence and core densities, and change from \Mg{38} to \Mg{40} of the number of neutrons in the $pf$ shell, $\Delta N_{pf}$, and of its $p$-wave and $f$-wave parts, $\Delta N_p$ and $\Delta N_f$ (see Table~\ref{tab:conf}). Radii are in fm.}\label{tab:halo}
\begin{ruledtabular}
\begin{tabular}{lccc}
$\theta_{\aTV}$ & 1.00 & 1.24 & 1.33\\
\hline
$\Stn$ & 2.64 & 1.13 & 0.63\\
$\lambda_n$ & $-1.16$ & $-0.48$ & $-0.26$\\
$r_n$ & 3.924 & 4.007 & 4.045\\
$N_v$ & 4.23 & 4.30 & 4.33\\
$r_v$ & 4.95 & 5.17 & 5.28\\
$r_c$ & 3.71 & 3.76 & 3.78\\
$\beta_v/\beta_c$ & 0.78 & 0.65 & 0.58\\
$\Delta N_{pf}$ & 1.89 & 1.85 & 1.84\\
$\Delta N_p$ & 0.64 & 0.74 & 0.79\\
$\Delta N_f$ & 1.25 & 1.11 & 1.05\\
\end{tabular}
\end{ruledtabular}
\end{table}

\begin{table*}[tb]
\caption{Canonical neutron levels of the $pf$ shell in \Mg{38} and \Mg{40} from the full solver with the standard pairing cutoff, for PC-PK1 and for $\theta_{\aTV}=1.24$ and $1.33$: single-particle energy $\epsilon$ (MeV), occupation number $2v^2$, and fraction $P_p$ of $p$-wave components (\%). The levels are labeled by $\Omega^\pi$ and their main spherical components. In each block the horizontal line below the $3/2^-$ ($f_{7/2}$) level marks the gap that separates core and valence levels in Table~\ref{tab:halo}, and the last lines give the occupation of all other negative-parity levels above the $1p$ shell and the number of neutrons in the $pf$ shell with its $p$-wave and $f$-wave parts.}\label{tab:conf}
\begin{ruledtabular}
\begin{tabular}{lrcrrcrrcr}
 & \multicolumn{3}{c}{$\theta_{\aTV}=1.00$} & \multicolumn{3}{c}{$\theta_{\aTV}=1.24$} & \multicolumn{3}{c}{$\theta_{\aTV}=1.33$}\\
Level & $\epsilon$ & $2v^2$ & $P_p$ & $\epsilon$ & $2v^2$ & $P_p$ & $\epsilon$ & $2v^2$ & $P_p$\\
\hline
\multicolumn{10}{l}{\Mg{38}}\\
$1/2^-$ ($f_{7/2}$, $p_{3/2}$) & $-6.52$ & 1.95 & 41 & $-5.59$ & 1.95 & 44 & $-5.26$ & 1.95 & 46\\
$3/2^-$ ($f_{7/2}$) & $-4.26$ & 1.83 & 16 & $-3.33$ & 1.80 & 18 & $-3.00$ & 1.79 & 19\\
\hline
$1/2^-$ ($f_{7/2}$, $p_{1/2}$) & $-1.93$ & 1.05 & 45 & $-1.28$ & 1.11 & 45 & $-1.05$ & 1.12 & 45\\
$5/2^-$ ($f_{7/2}$) & $-1.46$ & 0.78 & 0 & $-0.58$ & 0.71 & 0 & $-0.27$ & 0.68 & 0\\
$1/2^-$ ($f_{5/2}$, $p_{3/2}$, $p_{1/2}$) & 0.99 & 0.12 & 40 & 1.42 & 0.13 & 47 & 1.55 & 0.14 & 50\\
$3/2^-$ ($p_{3/2}$) & 1.59 & 0.07 & 99 & 1.70 & 0.09 & 99 & 1.73 & 0.10 & 99\\
$7/2^-$ ($f_{7/2}$) & 2.33 & 0.07 & 0 & 3.10 & 0.07 & 0 & 3.37 & 0.07 & 0\\
$1/2^-$ ($f_{5/2}$) & 3.40 & 0.03 & 15 & 3.66 & 0.03 & 8 & 3.74 & 0.04 & 6\\
$3/2^-$ ($f_{5/2}$) & 3.70 & 0.04 & 16 & 4.37 & 0.04 & 8 & 4.59 & 0.05 & 6\\
Other levels & & 0.03 & & & 0.04 & & & 0.04 & \\
\hline
$N_{pf}$ & & 5.97 & & & 5.97 & & & 5.97 & \\
$N_p$ & & 1.70 & & & 1.85 & & & 1.91 & \\
$N_f$ & & 4.21 & & & 4.07 & & & 4.01 & \\
\hline\hline
\multicolumn{10}{l}{\Mg{40}}\\
$1/2^-$ ($f_{7/2}$, $p_{3/2}$) & $-6.75$ & 1.97 & 44 & $-5.74$ & 1.96 & 48 & $-5.38$ & 1.96 & 49\\
$3/2^-$ ($f_{7/2}$) & $-4.68$ & 1.91 & 17 & $-3.65$ & 1.89 & 19 & $-3.28$ & 1.87 & 20\\
\hline
$1/2^-$ ($f_{7/2}$, $p_{1/2}$) & $-2.54$ & 1.70 & 45 & $-1.76$ & 1.65 & 45 & $-1.48$ & 1.63 & 45\\
$5/2^-$ ($f_{7/2}$) & $-2.02$ & 1.45 & 0 & $-1.04$ & 1.30 & 0 & $-0.68$ & 1.23 & 0\\
$1/2^-$ ($f_{5/2}$, $p_{3/2}$, $p_{1/2}$) & 0.17 & 0.31 & 52 & 0.61 & 0.37 & 64 & 0.73 & 0.40 & 69\\
$3/2^-$ ($p_{3/2}$) & 0.56 & 0.19 & 99 & 0.81 & 0.28 & 100 & 0.88 & 0.32 & 100\\
$7/2^-$ ($f_{7/2}$) & 1.69 & 0.14 & 0 & 2.49 & 0.14 & 0 & 2.78 & 0.14 & 0\\
$1/2^-$ ($f_{5/2}$) & 2.51 & 0.06 & 5 & 2.84 & 0.08 & 2 & 2.97 & 0.09 & 1\\
$3/2^-$ ($f_{5/2}$) & 2.98 & 0.07 & 5 & 3.63 & 0.08 & 3 & 3.86 & 0.08 & 2\\
Other levels & & 0.05 & & & 0.06 & & & 0.08 & \\
\hline
$N_{pf}$ & & 7.85 & & & 7.82 & & & 7.81 & \\
$N_p$ & & 2.33 & & & 2.58 & & & 2.70 & \\
$N_f$ & & 5.45 & & & 5.18 & & & 5.05 & \\
\end{tabular}
\end{ruledtabular}
\end{table*}

Table~\ref{tab:halo} confirms the constraint obtained with the emulators.
At $\theta_{\aTV}=1.24$, close to the weighted mean, \Mg{40} is weakly bound.
As $\aTV$ increases, the binding becomes weaker, the valence radius grows, and the core changes little.
The valence density also becomes less deformed relative to the core.
About four neutrons occupy levels above the gap.
Of the neutrons gained in the $pf$ shell from \Mg{38} to \Mg{40}, the $p$-wave share increases and the $f$-wave share decreases.
The $f$-wave component nevertheless remains the larger one.

Whether this extension is a halo depends on both the separation energy and the orbital composition of the weakly bound and continuum levels; see Table~\ref{tab:conf}.
With PC-PK1, $\Stn(^{40}{\rm Mg})$ is still large.
Levels of positive energy already carry some $p$-wave strength, but their occupations remain small.
Most of the two neutrons added to \Mg{38} go into bound levels dominated by $f_{7/2}$.
The large separation energy therefore does not support a halo.
This is consistent with the $f$-wave dominated valence structure of \Mg{40} reported in Ref.~\cite{Sun2021AMP}.

Increasing $\theta_{\aTV}$ changes both the separation energy and the orbital composition.
The separation energy enters the weakly bound region.
The positive-energy $1/2^-$ and $3/2^-$ levels move closer to the Fermi energy, their occupations increase, and their $p$-wave fractions become larger.
A $p$-wave halo then develops as $\aTV$ increases.
This can be seen in Fig.~\ref{fig:dens}: the neutron density tail of \Mg{40} grows faster at large distances than that of \Mg{38}.
Near the coupling selected by AME2020, the halo is already developing, and it is more pronounced at $\theta_{\aTV}=1.33$.
The $f_{7/2}$ orbitals still carry the larger share of the added neutrons, but the growing $p$-wave component is sufficient to extend the tail. 

\subsection{Heavier Mg isotopes and the drip line}\label{sec:drip}

\begin{table}[tb]
\caption{Emulators for \Mg{42} constructed from the training solutions of \Mg{40} in a common Dirac Woods-Saxon basis: (A) reduced basis, field modes and density modes of \Mg{40}; (B) reduced basis of \Mg{40} with fields and densities evaluated in the full basis; (C) as (A) with five full solutions of \Mg{42} added. Maximum deviations from the full solver over $11$ test points, mean time per run with Broyden mixing, and speed-up.}\label{tab:mg42}
\begin{ruledtabular}
\begin{tabular}{lccc}
 & A & B & C\\
\hline
$d_n/d_p$ & 334/68 & 334/68 & 355/75\\
$\delta E_B$ (keV) & 5.0 & 3.6 & 2.1\\
$\delta r_n$ ($10^{-4}$ fm) & 37 & 6.7 & 2.9\\
$\delta\beta_n$ ($10^{-4}$) & 78 & 30 & 4.8\\
$\delta E^n_{\rm pair}$ (keV) & 46 & 21 & 4.9\\
$\delta\lambda_n$ (keV) & 23 & 9.2 & 2.2\\
Time (s) & 1.86 & 7.85 & 1.54\\
Speed-up & 24 & 6 & 28\\
\end{tabular}
\end{ruledtabular}
\end{table}

The isotopes beyond \Mg{40} have not been observed.
Instead of training a separate emulator for each of them, we solve them in the Dirac Woods-Saxon basis of \Mg{40} and reuse its reduced representation.
Table~\ref{tab:mg42} compares three constructions for \Mg{42}.
In variant A, the reduced basis and the field and density modes of \Mg{40} are taken over, and no further full solution of \Mg{42} is added.
The binding energy is already reproduced to a few keV, with a large speed-up, although \Mg{42} is less deformed than \Mg{40}.
Variant B keeps the same reduced basis but evaluates the fields and densities in the full space.
The error in the energy is of the same size.
The reduced basis itself therefore spans the solutions of \Mg{42}.
The larger errors of variant A in the radius and the deformation come from the transferred modes, and the speed-up is much smaller.
Variant C adds five full solutions of \Mg{42} and recovers the accuracy of an emulator trained for that nucleus.
The plain transfer in variant A is already useful: the offline truncation does not have to be rebuilt for \Mg{42}.
The quasi-Newton data of \Mg{40} transfer less well.
At some test points the error in the energy is larger, so these data are generated for the nucleus under study.

\Mg{44} and \Mg{46} are less deformed.
Adding $12$ and $15$ full solutions to the training set of \Mg{40} restores the accuracy obtained for the lighter isotopes, and the calculations are about $25$ times faster than with the full solver.
For \Mg{44}, the full solver converged at nine of the eleven test points.

\begin{figure*}[tb]
\includegraphics[width=0.92\textwidth]{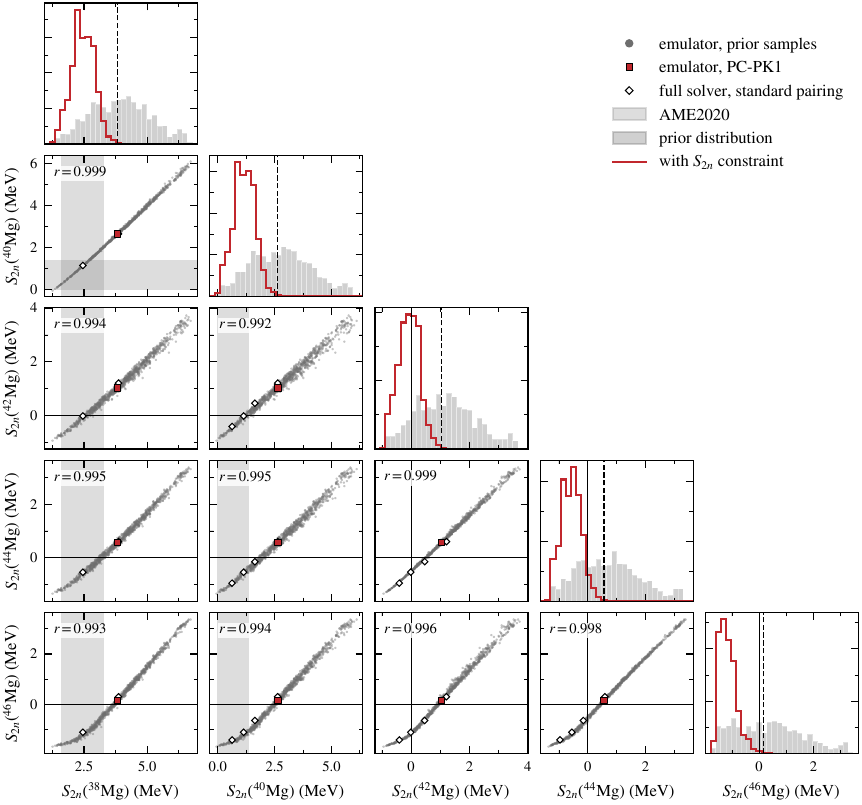}
\caption{Two-neutron separation energies of \Mg{38\text{--}46} from the emulators for the $953$ samples of the prior distribution for which all six isotopes converged (dots), with the correlation coefficient $r$ of each pair. Squares mark PC-PK1 and bands the AME2020 values of \Mg{38} and \Mg{40}; diamonds show the full solver with the standard pairing space for $\theta_{\aTV}=1.00$, $1.15$, $1.24$, and $1.33$ ($1.00$ and $1.24$ in the first column). Diagonal panels: distributions for the prior (filled) and with the weights of Eq.~\eqref{eq:weight} (line); the dashed line marks PC-PK1.}\label{fig:chain}
\end{figure*}

\begin{table}[tb]
\caption{Probabilities that \Mg{42}, \Mg{44}, and \Mg{46} are bound and that the drip line is located at a given isotope, and mean values with standard deviations of the two-neutron separation energies (MeV) and of the neutron Fermi energy (MeV) and neutron radius (fm) of \Mg{42}, for the prior distribution, with the constraint from $\Stn(^{40}{\rm Mg})$ alone, and with the constraint of Eq.~\eqref{eq:weight}. The uncertainties of the probabilities are sampling errors. Isotopes beyond \Mg{46} were not calculated.}\label{tab:prob}
\begin{ruledtabular}
\begin{tabular}{lccc}
 & Prior & $\Stn(^{40}{\rm Mg})$ & Eq.~\eqref{eq:weight}\\
\hline
$P[\Stn(^{42}{\rm Mg})>0]$ & $0.87\pm0.01$ & $0.44\pm0.03$ & $0.43\pm0.03$\\
$P[\Stn(^{44}{\rm Mg})>0]$ & $0.71\pm0.01$ & $0.08\pm0.02$ & $0.05\pm0.01$\\
$P[\Stn(^{46}{\rm Mg})>0]$ & $0.58\pm0.02$ & $0.01\pm0.01$ & $<0.01$\\
$P[\lambda_n(^{42}{\rm Mg})<0]$ & $0.90\pm0.01$ & $0.55\pm0.03$ & $0.55\pm0.03$\\
\hline
Drip line at \Mg{40} & $0.12\pm0.01$ & $0.55\pm0.03$ & $0.57\pm0.03$\\
Drip line at \Mg{42} & $0.16\pm0.01$ & $0.36\pm0.03$ & $0.38\pm0.03$\\
Drip line at \Mg{44} & $0.13\pm0.01$ & $0.07\pm0.02$ & $0.05\pm0.01$\\
\Mg{46} or beyond & $0.58\pm0.02$ & $0.01\pm0.01$ & $<0.01$\\
\hline
$\Stn(^{42}{\rm Mg})$ & $1.18\pm1.01$ & $-0.06\pm0.41$ & $-0.07\pm0.36$\\
$\Stn(^{44}{\rm Mg})$ & $0.73\pm1.07$ & $-0.56\pm0.41$ & $-0.57\pm0.35$\\
$\Stn(^{46}{\rm Mg})$ & $0.36\pm1.25$ & $-1.13\pm0.38$ & $-1.16\pm0.32$\\
$\lambda_n(^{42}{\rm Mg})$ & $-0.65\pm0.52$ & $-0.02\pm0.21$ & $-0.02\pm0.18$\\
$r_n(^{42}{\rm Mg})$ & $4.08\pm0.10$ & $4.21\pm0.07$ & $4.21\pm0.06$\\
\end{tabular}
\end{ruledtabular}
\end{table}

The $1000$ samples were propagated through an emulator of \Mg{42} built as in variant C, but with eight full solutions of \Mg{42}, and through the enriched emulators of \Mg{44} and \Mg{46}.
Figure~\ref{fig:chain} and Table~\ref{tab:prob} use the $953$ samples in which all six isotopes converge.

Figure~\ref{fig:chain} shows that the separation energies from \Mg{38} to \Mg{46} move together.
With PC-PK1 they are $1.04$, $0.57$, and $0.16$~MeV for \Mg{42}, \Mg{44}, and \Mg{46}, so the drip line is at \Mg{46}~\cite{Sun2021SciBull}.
For every pair, the correlation coefficient satisfies $r\ge0.992$, because each separation energy is controlled by $\aTV$.
Each separation energy is therefore nearly a linear function of that of the preceding isotope.
Straight-line fits to the $953$ samples give
\begin{align}
\Stn(^{42}{\rm Mg})&=0.76\,\Stn(^{40}{\rm Mg})-0.95~{\rm MeV},\nonumber\\
\Stn(^{44}{\rm Mg})&=1.06\,\Stn(^{42}{\rm Mg})-0.51~{\rm MeV},\label{eq:chain}\\
\Stn(^{46}{\rm Mg})&=1.16\,\Stn(^{44}{\rm Mg})-0.49~{\rm MeV},\nonumber
\end{align}
and the samples scatter about these lines by less than $0.15$~MeV.
\Mg{42}, \Mg{44}, and \Mg{46} are therefore bound when $\Stn(^{40}{\rm Mg})$ exceeds about $1.25$, $1.90$, and $2.42$~MeV, respectively.
In no sample is a heavier isotope bound while a lighter one is unbound.
The drip line is thus the last isotope with a positive separation energy, and its position follows from $\Stn(^{40}{\rm Mg})$.
Because of the scatter, this rule fails only for the samples that lie close to one of the thresholds.

Table~\ref{tab:prob} gives the corresponding probabilities.
For the prior, the drip line is at \Mg{46} or beyond in $58\%$ of the samples.
With the weights of Eq.~\eqref{eq:weight}, it moves to \Mg{40} or \Mg{42}, with probabilities $0.57\pm0.03$ and $0.38\pm0.03$.
The probability for \Mg{44} is $0.05\pm0.01$, and \Mg{46} is bound in less than $1\%$ of the weighted samples.
Weighting by $\Stn(^{40}{\rm Mg})$ alone gives essentially the same result.
The probability that \Mg{42} is bound is $0.43\pm0.03$ if it is taken from $\Stn$, and $0.55\pm0.03$ if it is taken from $\lambda_n$.
The shell-model calculation of Ref.~\cite{Tsunoda2020} predicts a bound \Mg{42}.
Earlier DRHBc calculations found \Mg{42} and \Mg{44} to be deformed halo nuclei, with shape decoupling between the core and the halo~\cite{Zhou2010,Li2012,Sun2021SciBull}.

The weighted mean $\Stn(^{40}{\rm Mg})=1.15$~MeV lies close to the threshold for \Mg{42}.
This is why the probabilities for \Mg{40} and \Mg{42} are comparable.
The AME2020 central value, $0.67$~MeV, would place the drip line at \Mg{40}.
Within the present model, mass measurements of \Mg{38} and \Mg{40} that fix $\Stn(^{40}{\rm Mg})$ to a few hundred keV would therefore decide between the two, unless the measured value lies close to the threshold.
That threshold is $1.25$~MeV for the emulators and $1.14$~MeV for the full solver with the standard pairing cutoff (Sec.~\ref{sec:window}).
Shifts of $0.1$~MeV in $\Stn(^{42}{\rm Mg})$, including the pairing-space correction of Sec.~\ref{sec:window}, change the probabilities at this level.
Including the anticorrelation of the two reference values (Sec.~\ref{sec:num}) lowers $\Stn(^{40}{\rm Mg})$ by about $0.1$~MeV and increases the probability that the drip line is at \Mg{40}.
The drip line remains at \Mg{40} or \Mg{42}.
For $\lambda_n>0$, only the sign of $\Stn$ is meaningful in a box calculation.
This is seen in Fig.~\ref{fig:chain} as the flattening of $\Stn(^{46}{\rm Mg})$ at negative values.
The emulators follow the prolate minima.
For PC-PK1, a spherical solution of \Mg{46} lies only $0.05$~MeV above the prolate one, and $0.63$~MeV above it at $\theta_{\aTV}=1.24$.
Where the spherical solution is the lower one, \Mg{46} is more bound than the emulators give.
The prior probability for \Mg{46} is therefore a lower limit.
The constrained probabilities are not affected.

\subsection{Dependence on the pairing space and on the rotational correction}\label{sec:window}

\begin{figure}[tb]
\includegraphics[width=\columnwidth]{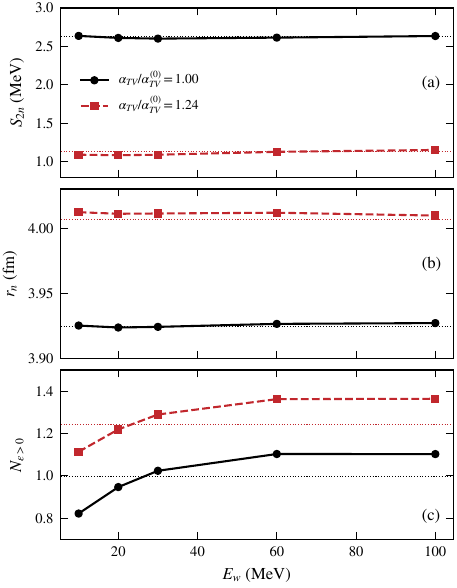}
\caption{Full-solver results for \Mg{40} as functions of the window $E_w$ on the basis energies, with the pairing strength refitted for each window: (a) two-neutron separation energy, (b) neutron radius, and (c) number of neutrons in canonical levels of positive energy, for $\theta_{\aTV}=1.00$ and $1.24$. Dotted lines show the results with the standard cutoff at a quasiparticle energy of $100$~MeV.}\label{fig:window}
\end{figure}
The emulators differ from the standard calculation in the definition of the pairing space.
In the emulators, the pairing space is a window on the basis energies.
In the standard calculation, it is a cutoff on the quasiparticle energy.
The window has two advantages for the emulator.
First, its weights depend only on the fixed energies of the basis states and not on the solution, so they are absorbed into the reduced operators once, in the offline stage.
A cutoff on the quasiparticle energy changes with the solution in every iteration.
The reduced problem reproduces this cutoff only if the reduced basis, which is built from the lower components $V_k$, also spans the upper components $U_k$ of all quasiparticle states below the cutoff of $100$~MeV.
Second, the pairing force then acts in a fixed space, and the RHB equations remain the stationarity conditions of the energy.
The reduced solution is variational within the span of $\Phi$, and errors of the solution enter the total energy only at second order, as seen in Table~\ref{tab:emu}.
Figure~\ref{fig:window} shows the effect obtained with the full solver for \Mg{40}.
The window $E_w$ is varied from $10$ to $100$~MeV, and the pairing strength is refitted for each window.
The separation energy and the neutron radius stay close to the standard calculation, while the occupation of levels with positive energy changes more.
The window of $10$~MeV used in the emulators shifts $\Stn$ and $r_n$ only slightly, and $\lambda_n$ by about $0.1$~MeV.

The same comparison was repeated for \Mg{42}, \Mg{44}, and \Mg{46} with the full solver.
The results are shown by the diamonds in Fig.~\ref{fig:chain}.
For \Mg{38} and \Mg{40}, the emulators agree with the standard calculation to better than $0.1$~MeV.
For the heavier isotopes, the separation energies are smaller by up to about $0.2$~MeV, because the window lowers their binding, and the effect is larger in the basis of \Mg{40}.
The basis itself is adequate.
The coupling selected by the separation energies is unchanged, but the thresholds at which \Mg{42}, \Mg{44}, and \Mg{46} become bound move down by about $0.1$~MeV.
The probability that \Mg{42} is bound then increases from $0.43$ to $0.55$, and a drip line at \Mg{40} or at \Mg{42} becomes about equally likely.
Differences of $0.1$~MeV are at the limit of what the present calculations can resolve.
For either pairing space, the drip line is at \Mg{40} or \Mg{42}.

The rotational correction used in the DRHBc mass table~\cite{Zhang2022} is not included in the present results.
It affects the separation energies through its variation along the isotopic chain.
It barely changes the selected coupling or the probability that \Mg{42} is bound.
For PC-PK1, however, it brings $\Stn(^{46}{\rm Mg})$ in the standard calculation to the limit of binding.
The cranking approximation on which this correction is based is questionable for the weakly deformed \Mg{46}.
We therefore do not include it in the main results.

\subsection{Consistency with nuclear matter and heavy nuclei}\label{sec:nm}

\begin{table}[tb]
\caption{Symmetry energy $J$ and its slope $L$ at saturation (MeV), and binding energies (MeV) and neutron skins (fm) of $^{48}$Ca and $^{208}$Pb from the full solver, for several scale factors of $\aTV$ with the other couplings at their PC-PK1 values. The calculations for $^{48}$Ca and $^{208}$Pb use $E_{\rm cut}=150$ and $100$~MeV, respectively. The last line gives reference values: $J$ and $L$ inferred from PREX-II~\cite{Reed2021}, binding energies from AME2020~\cite{Wang2021}, and neutron skins from CREX~\cite{Adhikari2022} and PREX-II~\cite{Adhikari2021}.}\label{tab:nm}
\begin{ruledtabular}
\begin{tabular}{lcccccc}
 & & & \multicolumn{2}{c}{$^{48}$Ca} & \multicolumn{2}{c}{$^{208}$Pb}\\
$\theta_{\aTV}$ & $J$ & $L$ & $E_B$ & $r_n-r_p$ & $E_B$ & $r_n-r_p$\\
\hline
1.00 & 35.6 & 113 & 415.09 & 0.223 & 1635.75 & 0.259\\
1.15 & 38.2 & 121 & 413.48 & 0.231 & 1622.10 & 0.275\\
1.24 & 39.8 & 125 & 412.52 & 0.235 & 1614.03 & 0.285\\
1.33 & 41.3 & 130 & 411.58 & 0.240 & 1606.04 & 0.294\\
\hline
Ref. & 38.1(47) & 106(37) & 416.00 & 0.121(35) & 1636.43 & 0.283(71)\\
\end{tabular}
\end{ruledtabular}
\end{table}

The distribution constrained by the Mg separation energies is not a recalibrated functional, and it has to be compared with other data.
Table~\ref{tab:nm} shows the consequences of a larger $\aTV$.
In uniform matter, $\aTV$ changes only the symmetry energy.
For $\theta_{\aTV}=1.24$, one obtains $J=39.8$~MeV and $L=125$~MeV.
These values are compatible with those inferred from the neutron skin of $^{208}$Pb measured by PREX-II~\cite{Adhikari2021,Reed2021}, but they lie above the averages of other analyses~\cite{Oertel2017}.
The neutron skin of $^{208}$Pb remains consistent with PREX-II.
The neutron skin of $^{48}$Ca is already larger than the CREX value with PC-PK1~\cite{Adhikari2022}, and it increases further.
The binding energy of $^{208}$Pb decreases by $21.7$~MeV, and that of $^{48}$Ca by $2.6$~MeV.
For comparison, the DRHBc mass table with PC-PK1 reproduces the known masses of even-even nuclei with a root-mean-square deviation of about $1.5$~MeV~\cite{Zhang2022}.
The binding energies of the Mg isotopes themselves change from an overbinding of $3$ to $6.5$~MeV to an underbinding of $2$ to $3$~MeV.

A rescaling of $\aTV$ therefore cannot be combined with a global description of nuclear masses.
The separation energies at the Mg drip line suggested by the evaluated masses require an isovector strength that the linear isovector channel of PC-PK1 cannot provide together with the masses of heavy nuclei.
A density-dependent isovector channel, or a calibration that includes drip-line data together with heavy nuclei, would be needed.
The emulator developed here makes such a calibration feasible.

\section{Summary}\label{sec:summary}

A reduced-basis emulator has been constructed for the DRHBc theory with point-coupling functionals.
The RHB equation, the local fields, and the densities are projected on bases obtained from a 
few tens of full solutions, so that a new coupling returns the complete ground state.
For \Mg{36\text{--}46} the emulators reproduce the binding energies of the full solver to a few keV.
With a quasi-Newton iteration they are about two orders of magnitude faster for \Mg{36,38,40}, and for \Mg{42,44,46} the speed-up is about $25$.

By sampling the couplings of PC-PK1 with these emulators,
we find that the neutron-excess properties of \Mg{40} are controlled by the isovector coupling $\aTV$.
The two-neutron separation energies from \Mg{38} to \Mg{46} therefore move together, and the position of the drip line follows $\Stn(^{40}{\rm Mg})$.
PC-PK1 places the drip line at \Mg{46}.
Weighting by the AME2020 separation energies of \Mg{38} and \Mg{40}, which are extrapolations, moves it to \Mg{40} or \Mg{42}, which are comparably likely.
As $\aTV$ increases into this range, \Mg{40} becomes weakly bound and develops a $p$-wave halo component, while $f_{7/2}$ orbitals still carry the larger share of the added neutrons.

The same isovector strength does not describe heavy nuclei.
It produces a symmetry energy near $40$~MeV and underbinds $^{208}$Pb by about $22$~MeV.
The distribution used here is a wide prior on the isovector channel, updated by the Mg separation energies, not the posterior of a calibration of PC-PK1 to its original fit data.
A measurement of the masses of \Mg{38} and \Mg{40} would decide whether the drip line lies at \Mg{40} or at \Mg{42}, unless $\Stn(^{40}{\rm Mg})$ lies close to the threshold between them.

\section*{Data availability}

The data that support the findings of this article, together with the scripts that generate the figures and the tables, are available upon request.

\begin{acknowledgments}
This work was supported in part by the National Natural Science Foundation of China under Grant No.~12447101 and the Strategic Priority Research Program of the Chinese Academy of Sciences under Grant No.~XDB1550100.
An artificial-intelligence model was used under the direction of the author to modify the emulator code, to carry out and summarize the calculations, and to draft the text.
The author specified the method, the calculations, and the tests.
The author revised the manuscript substantially and takes full responsibility for its content.
\end{acknowledgments}

\bibliography{refs}

\end{document}